\documentclass{svjour3}  
\usepackage{graphicx}
\usepackage{subcaption}
\usepackage{float}
\usepackage{algorithm}
\usepackage{algorithmicx}
\usepackage{algpseudocode}
\usepackage{mathrsfs}
\usepackage{graphicx}
\usepackage{color}
\usepackage{bm}
\usepackage{mathrsfs}
\usepackage{amsmath}  
\usepackage{amssymb}   
\usepackage{booktabs}
\usepackage{lmodern} 
\usepackage{fix-cm}
\usepackage{mathrsfs} 
\usepackage{placeins}
\usepackage{xcolor}

\usepackage[natbibapa]{apacite}

\usepackage{apalike}

\begin{document}

\title{A High-Order Compact ADI–IMEX Penalty Method for American Put Option Pricing under the Bates Stochastic Volatility Jump-Diffusion Model
\thanks{The authors were supported by the VEGA 1-0493-24 research project. }
}

\titlerunning{High-Order Compact ADI–IMEX Penalty Method for Pricing American Options}

\author{
Neda Bagheri Renani  \and Daniel \v{S}ev\v{c}ovi\v{c}
}

\authorrunning{N. B. Renani  \and D. \v{S}ev\v{c}ovi\v{c} }

\institute{ N.B. Renani  \and D. \v{S}ev\v{c}ovi\v{c} \at Department of Applied Mathematics and Statistics, Comenius University\\ Mlynsk\'a dolina, 84248 Bratislava, Slovakia \email{\{neda.bagheri, sevcovic\}@fmph.uniba.sk} }

\date{Received: date / Accepted: date}

\maketitle

\begin{abstract}
We develop a high-order compact ADI-IMEX penalty method for pricing American put options under the Bates stochastic-volatility jump-diffusion model. After applying a logarithmic transformation in the asset price and reversing time, the pricing problem is formulated as a two-dimensional obstacle partial integro-differential equation. 
The local differential operator is discretized by a fourth-order compact
finite-difference scheme, while time integration is implemented through a
Douglas-type ADI splitting for the
directional local terms.
 The nonlocal jump term is explicitly treated and the early-exercise constraint is enforced through a monotone Moreau-Yosida-type penalty formulation. 
At the theoretical level, we establish
a conditional $\varepsilon$-convergence
result for an auxiliary one-step
penalized problem with fixed data,
under an explicit $M$-matrix
assumption on the discrete local
operator.
An independent smooth-function test
illustrates the fourth-order spatial
accuracy of the local compact operator.
European Bates prices are compared with
Fourier-inversion reference values,
while American Heston and American Bates
prices are examined through grid refinement.
The results reveal grid sensitivity and
small violations of finite-penalty obstacles.
They do not establish a general convergence
order for the complete Douglas ADI-IMEX
penalty scheme.

\end{abstract}

\keywords{American options \and Bates model \and stochastic volatility \and jump--diffusion \and obstacle PIDE \and high-order compact scheme \and ADI-IMEX \and penalty method.}

\subclass{90C51 \and 90C30 \and 65K05 \and 90C55 \and 90C22}

\section{Introduction}

The classical Black-Scholes model does not
account for stochastic volatility or
discontinuous asset-price movements.
The Heston model incorporates stochastic
volatility \cite{Heston1993}, while Merton's
jump-diffusion model introduces price jumps
\cite{Merton1976JFE}.
The Bates model combines both features
\citep{Bates1996}, providing a flexible
framework for option pricing under
stochastic volatility and jump risk;
see also
\cite{ContTankov2004Book,DuffiePanSingleton2000Econometrica}.
Recent applications and numerical studies
include
\cite{Bates2022Empirical,HozmanTichy2022BatesDG,AgazzottiAguilarRinellaKirkby2025SVDEJ}.

For American put options, the Bates model gives rise to a two-dimensional partial integro-differential complementarity problem with an obstacle constraint. In addition to the free-boundary structure associated with early exercise, the governing equation contains mixed derivatives, degeneracy near the zero-variance boundary, and a nonlocal jump integral. These features make the construction of accurate and efficient numerical methods particularly challenging. Analytical and numerical investigations of related free-boundary and American option problems include \cite{SevcovicFreeBoundary2001,lauko2010comparison,Zvan1998,dHalluinForsythLabahn2004NumerMath,Clevenhaus2020}, while operator-splitting approaches for American-style contracts were developed in \cite{IkonenToivanen2004AML,Ikonen2008}.

Finite-difference methods remain among the most widely used numerical tools in option pricing \cite{TavellaRandall2000Wiley}. For multidimensional stochastic-volatility models, alternating direction implicit (ADI) schemes provide an efficient treatment of mixed-derivative differential operators \cite{inTHoutFoulon2010IJNAM,bagheri2017comparison}. For jump-diffusion PIDEs, implicit--explicit (IMEX) methods are especially attractive because they treat the local differential part implicitly while handling the nonlocal jump term explicitly \cite{AndersenAndreasen2000RDR,SalmiToivanen2014ANM}. These developments naturally motivate the construction of accurate and computationally efficient higher-order schemes for American options under the Bates model.

In this paper, we develop a high-order compact ADI-IMEX penalty method for pricing American put options under the Bates stochastic-volatility jump-diffusion framework. After applying a logarithmic transformation in the asset-price variable and reversing time, the problem is formulated as a two-dimensional obstacle partial integro-differential equation. 
The local operator is discretized using
 compact fourth-order finite differences,
while a Douglas-type ADI scheme with
$\theta_{\mathrm{ADI}}=1/2$ treats the
directional terms implicitly and the
mixed derivative explicitly.
 The nonlocal jump contribution is explicitly treated, and the early-exercise constraint is imposed through a monotone penalty formulation.

The contributions of the paper are twofold. First, we propose a unified numerical framework that combines high-order compact spatial discretization, ADI-IMEX time stepping, and penalty treatment for the American Bates problem. 
Second, under an explicit $M$-matrix
assumption on the discrete local operator,
we establish conditional
$\varepsilon$-convergence of an auxiliary
one-step penalized problem with fixed data
to its unique discrete obstacle solution.
Numerical experiments assess local 
HOC spatial accuracy, compare European
Bates prices with Fourier reference
values, and examine American Heston
and Bates prices through grid refinement, including the European Bates benchmark and the American Heston limit. In the full American Bates setting, the method shows reasonable agreement with refined-grid reference values, although the out-of-the-money regime remains more sensitive to spatial resolution.

The remainder of the paper is organized as follows. Section~\ref{sec:model} introduces the Bates model and the transformed obstacle PIDE. Section~\ref{sec:hoc_adi_imex} presents the numerical discretization. Section~\ref{sec:penalty_convergence} develops the penalty formulation and proves the convergence result. Section~\ref{sec:experiments} reports the numerical experiments, and Section~\ref{Conclusion} concludes the paper.

\section{Model for American Options under the Bates SVJ Model}\label{sec:model}

We consider an American-style option with payoff $g(S)$ under the Bates stochastic-volatility jump-diffusion model, which extends the Heston framework by incorporating Merton-type price jumps \cite{Heston1993,Merton1976JFE,Bates1996,ContTankov2004Book}. The early-exercise feature leads to a free-boundary PIDE formulation; see \cite{SevcovicFreeBoundary2001}.

\subsection{Risk-neutral dynamics}\label{subsec:dynamics}

Let $S(t)$ and $v(t)$ denote the asset price and instantaneous variance. Under the risk-neutral measure, the Bates stochastic-volatility jump-diffusion model is
\begin{equation}\label{eq:bates_sde}
\begin{aligned}
dS(t) &= \mu\,S(t)\,dt + \sqrt{v(t)}\,S(t)\,dW^S(t) + S(t)\,dJ(t),\\
dv(t) &= \kappa(\theta-v(t))\,dt + \sigma\sqrt{v(t)}\,dW^v(t),\quad
d\langle W^S,W^v\rangle_t=\rho\,dt
,
\end{aligned}
\end{equation}
where $\kappa$, $\theta$, $\sigma$, and $\rho$ are the mean-reversion speed, long-term variance, variance volatility, and instantaneous correlation \cite{Heston1993,Bates1996}. The jump process $J(t)$ is a compound Poisson with intensity $\lambda>0$ and multiplicative jumps $S\mapsto Se^z$, where the log-jump size $z$ has density $f(z)$ and is independent of $(dW^S,dW^v)$ \cite{Merton1976JFE,AndersenAndreasen2000RDR,ContTankov2004Book}. The drift $\mu$ is chosen so that the discounted asset price is a martingale under the risk-neutral measure. Setting $\lambda=0$ recovers the Heston model, whereas constant variance reduces \eqref{eq:bates_sde} to the Merton jump-diffusion model \cite{Heston1993,Merton1976JFE,Bates1996}.
\subsection{American put option pricing PIDE and obstacle problem formulation}\label{subsec:american_pide}
Let $V(S,v,t)$ denote the value of an American put option with maturity $T$ and payoff $g(S)=(K-S)^+$ in the Bates SVJ model with risk-free rate $r$. The early-exercise feature leads to the variational inequality
\begin{equation}\label{eq:american_obstacle_V}
\min\left\{
-V_t(S,v,t)-\mathcal{A}[V](S,v,t)
-\mathcal{I}[V](S,v,t),
\quad V(S,v,t)-g(S)
\right\}=0.
\end{equation}
for $(S,v,t)\in(0,\infty)\times(0,\infty)\times[0,T)$, with terminal condition $V(S,v,T)=g(S)$.

The local operator is
\begin{equation}\label{eq:local_A}
\mathcal{A}[V]
:= \frac{1}{2}S^2vV_{SS}
+\rho\sigma vSV_{Sv}
+\frac{1}{2}\sigma^2vV_{vv}
+rSV_S
+\kappa(\theta-v)V_v
-rV,
\end{equation}
and the jump operator is
\begin{equation}
\mathcal{I}[V](S,v,t):=
\lambda \int_{\mathbb{R}}
\Bigl(
V(Se^z,v,t)-V(S,v,t)-(e^z-1)SV_S(S,v,t)
\Bigr)f(z)\,dz.
\end{equation}
The compensator term ensures the integrability of the jump integral and preserves the martingale property of the discounted asset-price process \cite{Merton1976JFE,ContTankov2004Book}.

The obstacle formulation defines a continuation region, where $V>g$ and
\[
V_t+\mathcal{A}[V]+\mathcal{I}[V]=0,
\]
and an exercise region, where $V=g$. The interface between these regions is the free boundary $S_f(v,t)$.

Motivated by Eq.~(21) and
Theorem~5.1 in Section~5 of
\citet{CruzSevcovic2020},
which concern an American put option under
a one-dimensional exponential
L\'evy model, we impose the
analogous condition on the Bates
jump measure
$\nu(\mathrm{d}z)=\lambda f(z)\,\mathrm{d}z$:
\begin{equation}\label{13}
\lambda \int_{0}^{\infty} (e^{z}-1)\,f(z)\,dz \le r.
\end{equation}

Assuming the standard lower-threshold
structure of the American put exercise
region, $S\leq S_f(v,t)$, a downward
jump from an exercise point remains
in the exercise region. Consequently,
$V(Se^z,v,t)=K-Se^z$ for $z\leq0$.
For $z\geq0$, monotonicity in $S$
implies
$V(Se^z,v,t)\leq V(S,v,t)=K-S$.

Substituting these relations into the Bates operator, we obtain
\begin{eqnarray}
V_t &+& \frac{1}{2} S^2 v\, V_{SS} + \rho \sigma v S\, V_{Sv} + \frac{1}{2} \sigma^2 v\, V_{vv} 
 + r S\, V_S + \kappa(\theta - v)\, V_v - r \, V,
\nonumber\\
&& + \lambda \int_{\mathbb{R}}\left[V(Se^{z}, v, t)-V(S, v, t)-S\left(e^{z}-1\right)
V_S(S, v, t) \right] f(z) dz
\nonumber\\
&=& 
- r K  +  \lambda \int_{-\infty}^0\left[V(Se^{z}, v, t)-(K-S)- S\left(e^{z}-1\right)(-1) \right] f(z) dz
\nonumber\\
&& \quad\quad\ \ + \lambda \int_0^\infty\left[V(Se^{z}, v, t)-(K-S)- S\left(e^{z}-1\right)(-1) \right] f(z) dz
\\
&=& 
- r K  +  \lambda \int_0^\infty\left[V(Se^{z}, v, t)-(K-S) + S\left(e^{z}-1\right) \right] f(z) dz
\nonumber\\
&\le & 
- r K  +  \lambda S \int_0^\infty \left(e^{z}-1\right) f(z) dz
\le  K\left( - r  +  \lambda \int_0^\infty \left(e^{z}-1\right) f(z) dz\right) \le 0.
\nonumber
\end{eqnarray}

Condition~\eqref{13} controls the
upward-jump contribution and supports
the required obstacle inequality in
the exercise region. However, this
condition alone does not establish
the well-posedness of the two-dimensional
Bates problem.

The obstacle formulation is motivated
by the optimal-stopping interpretation
of American options; see
\citet{Pham1998OptimalStopping}
for jump-diffusion processes and
\citet{LambertonTerenzi2019}
for the Heston obstacle problem.
A complete well-posedness analysis
for the Bates PIDE is beyond
the scope of this paper.

Such free-boundary formulations are classical for diffusion models and have been extended to stochastic-volatility and jump-diffusion settings; see \cite{SevcovicFreeBoundary2001,Zvan1998,Ikonen2008,dHalluinForsythLabahn2004NumerMath}. These results provide the basis for the numerical methods developed in the following sections.

\subsection{Backward-time and log-price transformation}\label{subsec:transformation}

Introduce the backward-time variable $\tau=T-t$ and the
log-price variable $x=\ln(S/K)$, and define
$u(x,v,\tau)=K^{-1}V(Ke^x,v,T-\tau),
\ S=Ke^x$. By the chain rule, we obtain the following.
\[
u_x=\frac{S}{K}V_S,\qquad
u_{xx}-u_x=\frac{S^2}{K}V_{SS},\qquad
u_{xv}=\frac{S}{K}V_{Sv},\qquad
u_\tau=-\frac{1}{K}V_t,
\]
where the derivatives of $V$ are evaluated at
$(S,v,t)=(Ke^x,v,T-\tau)$.

Consequently, the American option pricing problem becomes:
\[
\min\left\{
-F[u](x,v,\tau),
\;u(x,v,\tau)-\tilde g(x)
\right\}=0,
\qquad
u(x,v,0)=\tilde g(x).
\]

where the transformed payoff is
\[
\tilde g(x)=\frac{g(Ke^x)}{K}=(1-e^x)^+;
\]
see \cite{SevcovicFreeBoundary2001,lauko2010comparison}. For the Bates SVJ model, the transformed operator is
\begin{equation}\label{eq:F_operator_xv}
\begin{aligned}
F[u]:={}&-u_{\tau}
+\frac{v}{2}\left(u_{xx}-u_x\right)
+\rho\sigma v\,u_{xv}
+\frac{\sigma^2v}{2}\,u_{vv}
+\kappa(\theta-v)\,u_v
+r\,u_x-r\,u \\
&\quad+\lambda\int_{\mathbb{R}}
\Big(u(x+z,v,\tau)-u(x,v,\tau)-(e^z-1)u_x(x,v,\tau)\Big)f(z)\,dz.
\end{aligned}
\end{equation}
Let $\kappa_J=\int_{\mathbb{R}}(e^z-1)f(z)\,dz<\infty$ denote the jump compensator. Because the jump term is written in compensated form, the corresponding risk-neutral drift adjustment is already incorporated and does not appear separately in the local part \cite{AndersenAndreasen2000RDR,Merton1976JFE,ContTankov2004Book}.

\subsubsection{Truncated computational domain and boundary conditions}
\label{computational domain}
Numerical computations are performed on the truncated computational domain $\Omega=[x_{\min},x_{\max}]\times[0,v_{\max}]$ with boundary conditions corresponding to the American put option:
\begin{equation}\label{eq:BC_x}
u(x_{\min},v,\tau)=1,\qquad u(x_{\max},v,\tau)=0,
\qquad 0\le v\le v_{\max},\ \ 0\le\tau\le T,
\end{equation}
and variance-boundary conditions
\begin{equation}\label{eq:BC_v}
u_v(x,0,\tau)=0,\qquad u_v(x,v_{\max},\tau)=0,
\qquad x_{\min}\le x\le x_{\max},\ \ 0\le\tau\le T.
\end{equation}

Conditions~\eqref{eq:BC_x}--\eqref{eq:BC_v}
are numerical boundary closures in the
truncated domain. In particular,
the left Dirichlet condition approximates
the limiting American put value as
$S\to0$, while the variance Neumann
conditions are imposed for numerical closure.
In the fully discrete scheme, one-sided boundary conditions are used near $\partial\Omega$
to enforce \eqref{eq:BC_x}--\eqref{eq:BC_v} within the compact discretization without ghost points.

\subsection{Variational formulation and admissible jump densities}

Under the transformation in Section~\ref{subsec:transformation}, the American put pricing problem admits the complementarity formulation
\begin{subequations}\label{eq:VI}
\begin{align}
F[u](x,v,\tau) &
\leq ~ 0, \label{eq:VIa}\\
u(x,v,\tau) &\ge \tilde g(x), \label{eq:VIb}\\
F[u](x,v,\tau)\bigl(u(x,v,\tau)-\tilde g(x)\bigr) &= 0, \label{eq:VIc}
\end{align}
\end{subequations}
for $(x,v,\tau)\in \mathbb{R}\times(0,\infty)\times(0,T]$, with the initial condition
\[
u(x,v,0)=\tilde g(x)=(1-e^x)^+.
\]
Here, $F$ denotes the transformed Bates operator from Section~\ref{subsec:transformation}. This obstacle formulation reflects the free-boundary structure induced by early exercise; cf.\ \cite{Zvan1998,IkonenToivanen2004AML,Bates1996,Heston1993,dHalluinForsythLabahn2004NumerMath}.
The Bates model considered here has
finite-activity compound-Poisson jumps
with Levy measure
$\nu(\mathrm{d}z)=\lambda f(z)\,\mathrm{d}z$,
where $f$ is a probability density.

Regarding the Merton specification used in
our experiments, $z\sim N(m,\delta^2)$.
Consequently,
$\int_{\mathbb{R}} e^z f(z)\,\mathrm{d}z
=e^{m+\delta^2/2}<\infty$,
ensuring the exponential moment
required for the compensated jump operator.

\subsection{Penalty formulation}\label{subsec:penalty}
To approximate the variational inequality \eqref{eq:VIa}--\eqref{eq:VIc}, we use a monotone Moreau-Yosida penalty method. Let $F$ denote the transformed Bates operator of Section~\ref{subsec:transformation}, including the local stochastic-volatility terms and the compensated jump integral. We seek $u_\varepsilon(x,v,\tau)$ satisfying
\begin{equation}\label{eq:penalty_equation}
F[u_\varepsilon](x,v,\tau)+P_\varepsilon\big(u_\varepsilon(x,v,\tau)-\tilde g(x)\big)=0,
\end{equation}
for $(x,v,\tau)\in\mathbb{R}\times(0,\infty)\times(0,T]$, with the initial condition
\[
u_\varepsilon(x,v,0)=\tilde g(x).
\]
A standard choice is
\begin{equation}\label{eq:penalty_term}
P_\varepsilon(u-\tilde g)=\varepsilon^{-1}(\tilde g-u)^+,\qquad (\cdot)^+=\max(\cdot,0),
\end{equation}
The penalty term is active wherever
$u_\varepsilon<\tilde g$ and penalizes
violations of the obstacle constraint.
As $\varepsilon\downarrow0$, the penalty
increasingly enforces the constraint
$u\geq\tilde g$.

Penalty and splitting methods of this type are standard for American options in stochastic-volatility and jump-diffusion models \cite{Zvan1998,IkonenToivanen2004AML,dHalluinForsythLabahn2004NumerMath,Ikonen2008}.


\section{HOC-ADI-IMEX Scheme with Penalty for the Transformed PIDE}\label{sec:hoc_adi_imex}

This section combines high-order compact
spatial discretization (HOC) 
\cite{DuringPitkin2019}, ADI splitting
\cite{IkonenToivanen2004AML,Ikonen2008},
explicit jump treatment
\cite{AndersenAndreasen2000RDR,SalmiToivanen2014ANM},
and penalty methods for American options
\cite{Zvan1998,dHalluinForsythLabahn2004NumerMath}.
Related Bates discretizations based on
discontinuous Galerkin and finite element
methods are presented in
\cite{HozmanTichy2022BatesDG,BagheriRenaniSevcovic2026BatesFEM},
respectively.

\subsection{IMEX—ADI time discretization}\label{subsec:IMEX_ADI}

For a smooth function $u=u(x,v,\tau)$,
we split the transformed operator
defined in Eq.~\eqref{eq:F_operator_xv} into
\[
F[u]=-u_\tau+L[u]+I[u],
\]
where the local operator is
\begin{align*}
L[u] := {}&
\frac{v}{2}(u_{xx}-u_x)
+\rho\sigma v u_{xv}
+\frac{\sigma^2v}{2}u_{vv}+\kappa(\theta-v)u_v
+ru_x-ru,
\end{align*}
and the nonlocal jump operator is
\begin{align*}
I[u] := \lambda\int_{\mathbb{R}}
\Big[&
u(x+z,v,\tau)-u(x,v,\tau) -(e^z-1)u_x(x,v,\tau)
\Big]f(z)\,dz.
\end{align*}
Let $\tau_n=n\Delta\tau$ and define
the discrete grid function
\[
U^n=(U_{i,j}^n)_{
0\leq i\leq N_x,\,
0\leq j\leq N_v},
\]
where $U_{i,j}^n$ is a numerical discrete approximation of $u(x_i,v_j,\tau_n)$. Here, $(x_i,v_j)$ are the spatial grid
nodes defined in Section~\ref{compact discretization}.

Following the IMEX approach for PIDEs, the local operator is treated implicitly, whereas the jump term is evaluated explicitly to avoid dense linear systems. The American constraint is enforced by the monotone Moreau-Yosida penalty from Section~\ref{subsec:penalty}; cf.\ \cite{Zvan1998,IkonenToivanen2004AML,dHalluinForsythLabahn2004NumerMath,Ikonen2008,SalmiToivanen2014ANM}. 
Let $L_h$ and $I_h$ denote discrete 
local and compensated jump operators,
respectively. The unfactored
Crank-Nicolson-Adams-Bashforth
(CNAB) reference formulation and the
Douglas-type ADI splitting used in
the numerical computations are
presented in
Section~\ref{subsec:ADI_IMEX_penalty}.
These two formulations are not
algebraically identical;
see also
\cite{inTHoutFoulon2010IJNAM,
SalmiToivanen2014ANM,
BagheriRenaniSevcovic2026BatesFEM}.

A key implementation point is that the discrete derivative operators are multiplied by the corresponding coefficient matrices dependent on $v$. This scaling affects the assembly of the local matrices in each ADI substep and is essential for a correct implementation.
\subsection{High-order compact discretization of the local operator}
\label{compact discretization}

We discretize the local part $L$ of the transformed operator $F[u]=-u_\tau+L[u]+I[u]$ on a uniform grid in $(x,v)$,
\begin{align}\label{tensor-product}
x_i=x_{\min}+i h_x,\qquad v_j=v_{\min}+j h_v,
\end{align}
with $h_x=(x_{\max}-x_{\min})/N_x$ and $h_v=(v_{\max}-v_{\min})/N_v$.

Here, $N_x$ and $N_v$ denote the numbers of
uniform grid subintervals in the $x$- and
$v$-directions, respectively. The grid indices
are $i=0,\ldots,N_x$ and $j=0,\ldots,N_v$.
Consequently, the computational grid contains
$(N_x+1)(N_v+1)$ nodes.

The discrete obstacle values are obtained
by evaluating the transformed payoff
defined in Section~\ref{subsec:transformation} at the spatial
 nodes of the grid. More precisely, we define
\[
\tilde g_{i,j}
:=
\tilde g(x_i)
=
(1-e^{x_i})^+
=:\tilde g_i,
\]
for all $i=0,\ldots,N_x$ and
$j=0,\ldots,N_v$.
Since the American put pay-off is
independent of the variance variable,
$\tilde g_{i,j}=\tilde g_i$ for every
variance index $j$.
The vector $\tilde g$ used in the
discrete penalty and obstacle problems
contains these payoff values in the
interior grid unknowns.

At a fixed time level $\tau_n$, let
$U=U^n=(U_{i,j}^n)$ denote the grid
function defined in
Section~\ref{subsec:IMEX_ADI}.
For the grid in \eqref{tensor-product},
set
\[
n_x=N_x+1,\qquad n_v=N_v+1.
\]
Then $U\in\mathbb{R}^{n_x\times n_v}$,
and the derivative arrays
$U_x,U_{xx},U_v,U_{vv}$ have the
same dimensions.
For $d\in\{x,v\}$, the matrices
\[
M_d^{(1)},\ M_d^{(2)},\
D_d,\ D_{dd}
\in\mathbb{R}^{n_d\times n_d},
\]
where $n_d=n_x$ for $d=x$ and
$n_d=n_v$ for $d=v$, act along
the corresponding grid lines.
Following the standard high-order compact (HOC) approach, first- and second-order derivatives in each coordinate direction are approximated by
\[
\begin{aligned}
M_x^{(1)}U_x &= D_xU,
&\qquad
M_x^{(2)}U_{xx} &= D_{xx}U,\\
U_v(M_v^{(1)})^{\mathsf T}
&=UD_v^{\mathsf T},
&\qquad
U_{vv}(M_v^{(2)})^{\mathsf T}
&=UD_{vv}^{\mathsf T}.
\end{aligned}
\]

For $d\in\{x,v\}$, $U_d$ and $U_{dd}$
denote the grid approximations of the
first and second derivatives, respectively.
On interior rows,
\[
\begin{aligned}
M_d^{(1)}
&=\operatorname{tridiag}
(\tfrac14,1,\tfrac14),&
D_d
&=\tfrac{3}{4h_d}
\operatorname{tridiag}(-1,0,1),\\
M_d^{(2)}
&=\operatorname{tridiag}
(\tfrac1{12},\tfrac56,\tfrac1{12}),&
D_{dd}
&=\tfrac1{h_d^2}
\operatorname{tridiag}(1,-2,1).
\end{aligned}
\]
Here, $\operatorname{tridiag}(a,b,c)$
denotes a tridiagonal matrix with
$a$, $b$, and $c$ on its lower,
main, and upper diagonals,
respectively. 
The endpoint rows use identity compact
averaging and fourth-order one-sided
differentiation.

We define the discrete differentiation
operators by
\[
\mathcal D_x
=(M_x^{(1)})^{-1}D_x,\ \ 
\mathcal D_{xx}
=(M_x^{(2)})^{-1}D_{xx},\ \ 
\mathcal D_v
=(M_v^{(1)})^{-1}D_v,\ \ 
\mathcal D_{vv}
=(M_v^{(2)})^{-1}D_{vv}.
\]
For related finite-difference methods
in option pricing, see
\cite{TavellaRandall2000Wiley,bagheri2017comparison}.
For ADI time stepping, we split $L=L_x+L_v+L_{xv}.$
More precisely, for a sufficiently smooth
function $w=w(x,v)$, we define directional 
operators by
\begin{align*}
L_x[w]
&=\frac{v}{2}w_{xx}
+\left(r-\frac{v}{2}\right)w_x
-\frac{r}{2}w,\quad 
L_v[w]
=\frac{\sigma^2v}{2}w_{vv}
+\kappa(\theta-v)w_v
-\frac{r}{2}w,\\
L_{xv}[w]
&=\rho\sigma v w_{xv}.
\end{align*}

Thus, the decomposition satisfies
$L[w]=L_x[w]+L_v[w]+L_{xv}[w]$.
The zero-order term $-rw$ is distributed
equally between the two directional operators.

For a grid function $W=(W_{i,j})$, we
define the discrete directional operators
at points in the interior grid by
\begin{align*}
(L_{x,h}[W])_{i,j}
={}&
\frac{v_j}{2}
(\mathcal D_{xx}W)_{i,j}
+
\left(r-\frac{v_j}{2}\right)
(\mathcal D_xW)_{i,j}
-\frac{r}{2}W_{i,j},
\\
(L_{v,h}[W])_{i,j}
={}&
\frac{\sigma^2v_j}{2}
(\mathcal D_{vv}W)_{i,j}
+
\kappa(\theta-v_j)
(\mathcal D_vW)_{i,j}
-\frac{r}{2}W_{i,j},
\\[4pt]
(L_{xv,h}[W])_{i,j}
={}&
\rho\sigma v_j
(\mathcal D_v\mathcal D_xW)_{i,j}.
\end{align*}
Here, $\mathcal D_v\mathcal D_x$
denotes the successive application
of the discrete first-derivative
operators in the two spatial directions.

For a grid array $W$, the expressions
$\mathcal D_v W$ and
$\mathcal D_{vv}W$ denote
$W\mathcal D_v^{\mathsf T}$ and
$W\mathcal D_{vv}^{\mathsf T}$,
respectively. Similarly,
$\mathcal D_v\mathcal D_x W$
denotes
$(\mathcal D_x W)\mathcal D_v^{\mathsf T}$.
The complete discrete local operator is
therefore defined as $L_h=L_{x,h}+L_{v,h}+L_{xv,h}$.
For fixed grid and model parameters,
let $N$ denote the number of free grid
unknowns. After separating the prescribed
boundary contributions, the discrete
local operator is represented by a fixed
matrix $A_h\in\mathbb{R}^{N\times N}$,
so that $L_h[w]=A_hw$ for
$w\in\mathbb{R}^N$.
Thus, for any $w_1,w_2\in\mathbb{R}^N$
and scalars $a_1,a_2\in\mathbb{R}$,
\[
L_h[a_1w_1+a_2w_2]
=a_1L_h[w_1]+a_2L_h[w_2].
\]
The known boundary contributions are
incorporated separately into the
right-hand side of the discrete system.

In the ADI scheme, $L_x$ and $L_v$ are treated implicitly, while $L_{xv}$ is handled explicitly, as is standard in stochastic-volatility ADI methods \cite{inTHoutFoulon2010IJNAM}.
Because the coefficients in \eqref{eq:F_operator_xv} depend on $v$, the discrete derivative operators are premultiplied by diagonal coefficient matrices evaluated at the variance nodes.
The resulting ADI substeps involve
one-dimensional linear systems in the
$x$- and $v$-directions, avoiding a
coupled two-dimensional solver.

\subsection{Approximation of the jump operator}\label{subsec:jump_approx}

The jump contribution in
Eq.~\eqref{eq:F_operator_xv}
is discretized at each variance level
$v_j$ and time level $\tau_n$.
The infinite integration domain is
truncated to $[-Z_{\max},Z_{\max}]$.
For the Gaussian log-jump density
with mean $m$ and standard deviation
$\delta$, the implementation uses
$Z_{\max}=M h_x$, where
$M=\max\{2,\lceil(|m|+8\delta)/h_x\rceil\}$.
This choice captures the Gaussian
tails without claiming a separately
verified error bound for the
compensated jump integral. Applying a quadrature rule with nodes $\{z_m\}_{m=-M}^M$ and weights $\{\omega_m\}_{m=-M}^M$ gives
\begin{equation}\label{eq:jump_quad_general}
\begin{aligned} I[u](x_i,v_j,\tau_n) \approx {} & \lambda \sum_{m=-M}^M \omega_m \Bigl( u(x_i+z_m,v_j,\tau_n)-u(x_i,v_j,\tau_n) \\ & \hphantom{\lambda \sum_{m=-M}^M \omega_m \Bigl(} -(e^{z_m}-1)u_x(x_i,v_j,\tau_n) \Bigr)f(z_m). \end{aligned}
\end{equation}
Defining effective weights
\begin{equation}\label{eq:wm_def}
w_m:=\omega_m f(z_m),\qquad -M\le m\le M,
\end{equation}
the semi-discrete jump operator becomes
\begin{equation}\label{eq:jump_discrete}
I_h[U^n](x_i,v_j)=\lambda \sum_{m=-M}^M w_m
\Bigl(U^n(x_i+z_m,v_j)-U^n(x_i,v_j)-(e^{z_m}-1)
(\mathcal D_xU^n)(x_i,v_j)
\Bigr).
\end{equation}

For fixed $v=v_j$, the leading term has a convolution structure in the $x$-direction. In particular, if the quadrature nodes are aligned with the uniform log-price grid, for example $z_m=m\Delta x$, then $U^n(x_i+z_m,v_j)=U^n(x_{i+m},v_j)$ and the leading summation reduces to the discrete convolution
\begin{equation}\label{eq:discrete_convolution}
\sum_{m=-M}^M w_m U^n(x_{i+m},v_j),
\end{equation}
which permits FFT acceleration for each fixed variance level.

We emphasize that the discrete convolution in
Eq.~\eqref{eq:discrete_convolution} represents
only the shifted-value contribution to the jump
operator, not the entire expression in
Eq.~\eqref{eq:jump_discrete}.
No terms are neglected.
Indeed, when the quadrature shifts are aligned
with the spatial grid, we may rewrite the full
discrete jump operator as
\begin{align*}
I_h[U^n](x_i,v_j)
&=\lambda\left(
C_{i,j}^n-\mu_0 U^n(x_i,v_j)
-\mu_1(\mathcal D_xU^n)(x_i,v_j)
\right).
\end{align*}
The quantities in this formula are defined by
\[
C_{i,j}^n
=\sum_{m=-M}^{M}w_m U^n(x_{i+m},v_j),\quad 
\mu_0
=\sum_{m=-M}^{M}w_m,\quad
\mu_1=\sum_{m=-M}^{M}w_m(e^{z_m}-1).
\]
The sum of shifted-values $C_{i,j}^n$
is computed without FFT acceleration.

In the reported computations, the Simpson
quadrature nodes are aligned with the
log-price grid, $z_m=mh_x$.
Shifted values are evaluated directly
at the grid nodes, with boundary extensions
used for shifts outside the computational
domain.
 The derivative term in \eqref{eq:jump_discrete} acts as the compensator contribution and preserves consistency with the martingale correction. For the Merton Gaussian jump density, the compensator integral is available in closed form and provides a convenient implementation check. 
The temporal treatment of the jump contribution,
including the explicit extrapolation used in
the IMEX scheme, is specified in Section~\ref{subsec:ADI_IMEX_penalty}.

\subsection{ADI—IMEX time integration with implicit penalty}\label{subsec:ADI_IMEX_penalty}

Combining the HOC spatial discretization of the local operator, the explicit jump discretization, and the Moreau-Yosida penalty formulation yields the semi-discrete system
\begin{equation}\label{semi-discrete system}
\frac{dU}{d\tau}=L_h[U]+I_h[U]+\varepsilon^{-1}(\tilde g-U)^+,
\end{equation}
where $L_h$ and $I_h$ denote discrete local and compensated jump operators, respectively.

For the unfactored reference time step,
we apply Crank--Nicolson averaging to
the local differential operator and
Adams--Bashforth extrapolation to the
explicit jump contribution. The penalty
term is evaluated at the new time level.
Thus,
\begin{equation}\label{implicitly}
\frac{U^{n+1}-U^n}{\Delta\tau}
=
\frac12 L_h(U^{n+1}+U^n)
+J_{\mathrm{AB2}}^n
+\varepsilon^{-1}
(\tilde g-U^{n+1})^+.
\end{equation}
Here, the explicit jump contribution is
defined by
\[
J_{\mathrm{AB2}}^n
=
\frac32 I_h[U^n]
-\frac12 I_h[U^{n-1}],
\qquad n\geq 1,
\]
with the starting value: $J_{\mathrm{AB2}}^0=I_h[U^0]$. The initial grid values are
$U^0_{i,j}=\tilde g(x_i)=(1-e^{x_i})^+$
at all interior nodes.

This treatment is standard in jump-diffusion and American-option computations \cite{SalmiToivanen2014ANM,dHalluinForsythLabahn2004NumerMath,Zvan1998,IkonenToivanen2004AML}.

To reduce the cost of the implicit solution, we split the problem into
\[
L_h=L_{x,h}+L_{v,h}+L_{xv,h}
\]
and apply a Douglas-type ADI factorization
with $\theta_{\mathrm{ADI}}=\tfrac12;$ \cite{inTHoutFoulon2010IJNAM,Ikonen2008,bagheri2017comparison}.
The mixed derivative term $L_{xv,h}$
is treated explicitly in the predictor
stage, while the directional correction
stages require only one-dimensional
linear system solves in the $x$- and
$v$-directions, avoiding a coupled
two-dimensional solve;
\cite{inTHoutFoulon2010IJNAM,TavellaRandall2000Wiley}.
At each time step from $\tau_n$ to
$\tau_{n+1}$, the solution $U^n$
is known. Here, $n$ denotes the
time-step index, while
$k=0,1,\ldots$ denotes the Picard
iteration index used to compute
$U^{n+1}$.
The Picard iteration starts from
$u^{(0)}=U^n$, and the penalty
term in iteration $k$ is defined by

\[
P^{(k)}
=
\varepsilon^{-1}
(\tilde g-u^{(k)})^+.
\]
For each Picard iteration, we apply a
Douglas-type ADI splitting with
$\theta_{\mathrm{ADI}}=\frac12$.
The predictor stage is given by
\begin{align*}
Y_0^{(k)}
={}& U^n+\Delta\tau\left[
(L_{x,h}+L_{v,h}+L_{xv,h})U^n
+J_{\mathrm{AB2}}^n+P^{(k)}
\right].
\end{align*}

The direction correction stages are
\begin{align*}
(\mathrm{Id}-\theta_{\mathrm{ADI}}
\Delta\tau L_{x,h})Y_1^{(k)}
&=Y_0^{(k)}
-\theta_{\mathrm{ADI}}
\Delta\tau L_{x,h}U^n,\\
(\mathrm{Id}-\theta_{\mathrm{ADI}}
\Delta\tau L_{v,h})Y_2^{(k)}
&=Y_1^{(k)}
-\theta_{\mathrm{ADI}}
\Delta\tau L_{v,h}U^n.
\end{align*}

The Picard iterate is updated by
under-relaxation:
\[
u^{(k+1)}
=u^{(k)}
+\omega_{\mathrm P}
\bigl(Y_2^{(k)}-u^{(k)}\bigr),
\qquad
\omega_{\mathrm P}=\frac12.
\]

The iteration is terminated when
\[
\|Y_2^{(k)}-u^{(k)}\|_\infty
\leq \mathrm{tol}_{\mathrm P}.
\]

In the reported computations, we use
$\mathrm{tol}_{\mathrm P}=10^{-9}$
and $k_{\max}=100$.
After convergence, the accepted solution
at the new time level is
$U^{n+1}=u^{(k+1)}$.
If convergence is not achieved within
$k_{\max}$ iterations, the nonlinear
solver reports nonconvergence.

The mixed-derivative contribution
$L_{xv,h}$ is explicitly evaluated 
in the predictor, whereas the two
directional operators are treated
implicitly in separate ADI substeps.
The Douglas ADI stages constitute
a splitting approximation to the
unfactored CNAB formulation in
Eq.~\eqref{implicitly}, rather than an exact
algebraic factorization.
To make this distinction precise,
let $A_0=L_{xv,h}$,
$A_1=L_{x,h}$, and $A_2=L_{v,h}$,
and set $h=\Delta\tau$.
For a fixed Picard iteration, define
\[
F^{(k)}=J_{\mathrm{AB2}}^n+P^{(k)},
\qquad
\Delta Y=Y_2^{(k)}-U^n.
\]
Eliminating the intermediate Douglas
stages gives the following relation
for the interior grid unknowns:
\[
\frac{\Delta Y}{h}
=(A_0+A_1+A_2)U^n+F^{(k)}+\theta_{\mathrm{ADI}}
(A_1+A_2)\Delta Y-\theta_{\mathrm{ADI}}^2
hA_1A_2\Delta Y.
\]
Thus, for $\theta_{\mathrm{ADI}}=1/2$,
the Douglas update differs in general
from the unfactored CNAB step,
particularly because the mixed
derivative $A_0$ is treated
explicitly.
Accordingly, the second-order
temporal consistency of the
unfactored CNAB formulation
is not asserted as a general
second-order convergence result
for the fully split Douglas scheme.
The conditional penalty convergence
analysis in Section~\ref{sec:penalty_convergence} concerns
the unfactored fixed-data problem.

Boundary conditions are imposed in each ADI substep by the compact one-sided formulas introduced earlier, with coefficient matrices assembled at the variance nodes. The penalty-convergence analysis in Section~\ref{sec:penalty_convergence} is stated for the unfactored penalized
Crank--Nicolson--Adams--Bashforth formulation, while the ADI scheme above is the computational realization used in the numerical experiments \cite{inTHoutFoulon2010IJNAM,IkonenToivanen2004AML}.

\section{Penalty enforcement and $\varepsilon$--convergence}\label{sec:penalty_convergence}

This section studies the enforcement
of the early-exercise constraint by
a monotone Moreau-Yosida penalty
and establishes conditional
$\varepsilon$-convergence for an
auxiliary one-step penalized problem
with fixed data and fixed
discretization parameters, under
the assumption that $-A_h$ is
an $M$-matrix; see \cite{Zvan1998,dHalluinForsythLabahn2004NumerMath,Clevenhaus2020}.
The result concerns an auxiliary
unfactored CNAB step with fixed
right-hand-side data under an
$M$-matrix assumption.
The fourth-order compact discretization
used in the numerical computations
generally does not preserve this
property. Therefore, the theorem
does not establish
$\varepsilon$-convergence of the
fully split HOC-Douglas ADI scheme.
Recall that a real square matrix
$B\in\mathbb{R}^{N\times N}$ is an
$M$-matrix (possibly singular) if
\[
B=s\,\mathrm{Id}-C,\qquad
C\geq 0,\qquad s\geq \rho(C),
\]
where $C\geq 0$ is understood
componentwise and $\rho(C)$ denotes
the spectral radius of $C$.
The matrix $B$ is nonsingular if
$s>\rho(C)$. In this case,
$B^{-1}\geq 0$ componentwise.

Let $U^{n,\varepsilon}$ denote the numerical
solution at time level $\tau_n$ obtained
with the penalty parameter $\varepsilon$.
More precisely, $U_{i,j}^{n,\varepsilon}$
denotes the numerical approximation
at the spatial point of the grid $(x_i,v_j)$
and the time level $\tau_n$, calculated
with the penalty parameter $\varepsilon$.
Here, $i=0,\ldots,N_x$ and
$j=0,\ldots,N_v$ are the spatial
grid indices defined in Section~\ref{compact discretization}.
Thus, $U_{i,j}^{n,\varepsilon}$
is the $(i,j)$-th component of the
grid function $U^{n,\varepsilon}$.
In the fully recursive time-stepping scheme,
the previously computed solution generally
depends on $\varepsilon$.
Rearranging Eq.~\eqref{implicitly}, we obtain
\begin{equation}\label{eq:penalty_operator_form}
T[U^{n+1,\varepsilon}]
-\varepsilon^{-1}
(\tilde g-U^{n+1,\varepsilon})^+
=b^{n,\varepsilon},
\end{equation}
where
\begin{equation}\label{eq:T_and_b}
\begin{aligned}
T[W]
&=
\left(\frac{1}{\Delta\tau}\mathrm{Id}
-\frac12 L_h\right)[W],
\quad b^{n,\varepsilon}
=
\left(\frac{1}{\Delta\tau}\mathrm{Id}
+\frac12 L_h\right)[U^{n,\varepsilon}]
+J_{\mathrm{AB2}}^{n,\varepsilon}.
\end{aligned}
\end{equation}

Here, $\mathrm{Id}$ denotes the identity operator.
To avoid ambiguity with the nonlocal jump
operator $\mathcal{I}$ and its discrete
counterpart $I_h$, we use $\mathrm{Id}$
exclusively to denote the identity operator,
so that $\mathrm{Id}[W]=W$.
The superscript $\varepsilon$
emphasizes the dependence of the
right-hand side on the penalty parameter.
For algebraic analysis, let
$W\in\mathbb{R}^N$ denote the vector
of unknowns in the interior grid.
For fixed grid and model parameters,
the discrete local operator is represented
by a fixed matrix $A_h$, so that
$L_h[W]=A_hW$.
Consequently,
$T=\Delta\tau^{-1}\mathrm{Id}-\frac12 A_h$
is linear.
The nonlinear penalty is treated
separately, while prescribed boundary
contributions are incorporated into
the right-hand side.
For the auxiliary one-step penalty analysis,
we fix the previously computed
time-level data independently of
$\varepsilon$. In this fixed-data setting,
the right-hand side is denoted by $b^n$
and is common to all penalty parameters.

This distinction is important: convergence
for a single step with fixed data does not,
by itself, establish convergence of the
entire recursively computed sequence.

For the auxiliary one-step problem
with a fixed right-hand side $b^n$,
the corresponding discrete obstacle
problem is
\begin{equation}\label{eq:discrete_obstacle}
\min\left\{
T[U^{n+1}]-b^n,\;
U^{n+1}-\tilde g
\right\}=0.
\end{equation}
Here, the minimum is understood
componentwise on the computational grid.

For the auxiliary discrete obstacle
problem in Eq.~\eqref{eq:discrete_obstacle}, a sufficient
condition for existence and uniqueness
is that $-A_h$, where
$L_h[W]=A_hW$ on the interior grid
unknowns, is an $M$-matrix,
possibly singular.
Indeed, for $\Delta\tau>0$, this
assumption implies that
\[
T=\frac{1}{\Delta\tau} \mathrm{Id}
-\frac12 A_h
\]
is a nonsingular $M$-matrix.
Under this assumption, for any fixed
vectors $b^n$ and $\tilde g$,
the discrete obstacle problem
in Eq.~\eqref{eq:discrete_obstacle} admits a unique solution.
The existence and uniqueness
of this solution are established
in the proof of Theorem~\ref{thm:penalty-convergence} below.

\begin{theorem}[Discrete one-step penalty convergence]
\label{thm:penalty-convergence}

Let $A_h\in\mathbb{R}^{N\times N}$
denote the matrix representation of
the discrete local operator $L_h$
in the unknowns of the interior grid.
Assume that $-A_h$ is an $M$-matrix,
possibly singular.

Since $\Delta\tau>0$, the matrix $T=\frac{1}{\Delta\tau}\mathrm{Id}-\frac12 A_h$
is a nonsingular $M$-matrix.
In particular, $T$ is invertible
and satisfies $T^{-1}\geq 0$
componentwise.

Let $b^n,\tilde g\in\mathbb{R}^N$
be fixed vectors independent of
$\varepsilon$.
For each $\varepsilon>0$, consider the
auxiliary penalized problem
\[
T[W^\varepsilon]
-\varepsilon^{-1}
(\tilde g-W^\varepsilon)^+
=b^n.
\]
This problem admits a unique solution
$W^\varepsilon$.

\medskip
\noindent\textbf{(i) Monotonicity in
$\varepsilon$.}
If $0<\varepsilon_1<\varepsilon_2$,
then $W^{\varepsilon_1}\geq W^{\varepsilon_2}$ componentwise.

\medskip
\noindent\textbf{(ii) Penalty consistency.}
For each fixed $\varepsilon_0>0$,
there exists a constant $C>0$,
independent of $\varepsilon$, such that
for $0<\varepsilon\leq\varepsilon_0$,
$0\leq (\tilde g-W^\varepsilon)^+
\leq C\varepsilon$
componentwise.

\medskip
\noindent\textbf{(iii) Convergence with the
discrete obstacle problem.}
As $\varepsilon\downarrow0$,
the family $W^\varepsilon$ converges
componentwise and monotonically
to the unique solution $W$ of
\[
\min\left\{
T[W]-b^n,\,
W-\tilde g
\right\}=0.
\]
Equivalently,
\[
\begin{aligned}
W&\geq\tilde g,\\
T[W]-b^n&\geq0,\\
\bigl(T[W]-b^n\bigr)
\odot(W-\tilde g)&=0.
\end{aligned}
\]

Here, $\odot$ denotes the componentwise
Hadamard product. More precisely,
for any $a,b\in\mathbb{R}^N$, it is
defined by $(a\odot b)_i=a_i b_i,
\qquad i=1,\ldots,N$.

\end{theorem}

\begin{proof}

Write $g=\tilde g$, $\lambda=\varepsilon^{-1}$,
and define
\[
\Phi_\lambda(w)
=
T[w]-\lambda(g-w)^+.
\]
All vector inequalities below are understood
componentwise.

\medskip
\noindent\textbf{Existence, uniqueness, and comparison.}
For any $w,z\in\mathbb{R}^N$, there exists
a diagonal matrix $D=D(w,z)$ with
$0\leq D_{ii}\leq 1$ such that
\[
(g-w)^+-(g-z)^+
=
-D(w-z).
\]
Consequently,
\[
\Phi_\lambda(w)-\Phi_\lambda(z)
=
(T+\lambda D)(w-z).
\]
Since $T$ is a nonsingular $M$-matrix,
$T+\lambda D$ is also a nonsingular
$M$-matrix, and hence
$(T+\lambda D)^{-1}\geq 0$.
It follows that
\[
\Phi_\lambda(w)\geq\Phi_\lambda(z)
\quad\Longrightarrow\quad
w\geq z.
\]
In particular, a solution of
$\Phi_\lambda(w)=b^n$, if it exists,
is unique.

To establish existence, let
$\mathbf{e}=(1,\ldots,1)^\top$ and set
$q=T^{-1}\mathbf{e}>0$.
Choose $a>\max_i T_{ii}$ and define
$B=a\,\mathrm{Id}-T\geq 0$.
Since $Bq=aq-\mathbf{e}$,
there exists $c\in[0,a)$ such that
$Bq\leq cq$.

For each component, define
$f_i(\xi)=a\xi-\lambda(g_i-\xi)^+$.
The function $f_i$ is strictly increasing,
maps $\mathbb{R}$ to $\mathbb{R}$,
and its inverse is Lipschitz continuous
with constant $1/a$.

The penalized equation is equivalent to
the fixed-point system
\[
w_i=f_i^{-1}
\bigl(b_i^n+(Bw)_i\bigr).
\]
In the weighted maximum norm
\[
\|w\|_q
=
\max_i\frac{|w_i|}{q_i},
\]
the associated fixed-point mapping
is a contraction with Lipschitz
constant at most $c/a<1$.
The Banach fixed-point theorem therefore
gives a unique solution $W^\varepsilon$.

\medskip
\noindent\textbf{(i) Monotonicity in
$\varepsilon$.}
Let $0<\varepsilon_1<\varepsilon_2$
and write
$\lambda_m=\varepsilon_m^{-1}$.
Then $\lambda_1>\lambda_2$.
Since
$\Phi_{\lambda_2}(W^{\varepsilon_2})=b^n$,
we obtain
\[
\begin{aligned}
\Phi_{\lambda_1}(W^{\varepsilon_2})
&=
b^n-(\lambda_1-\lambda_2)
(g-W^{\varepsilon_2})^+\leq b^n =\Phi_{\lambda_1}
(W^{\varepsilon_1}).
\end{aligned}
\]
By the comparison property established
above, $W^{\varepsilon_1}
\geq W^{\varepsilon_2}$. This proves (i).

\medskip
\noindent\textbf{(ii) Penalty consistency.}
Let $q=T^{-1}\mathbf{e}>0$ be as above.
Choose $M\geq0$ sufficiently large that
\[
\overline W=T^{-1}b^n+Mq
\geq g.
\]
Then
\[
\Phi_\lambda(\overline W)
=
T[\overline W]
=
b^n+M\mathbf{e}
\geq b^n.
\]
The comparison property implies
\[
W^\varepsilon\leq\overline W
\]
for every $\varepsilon>0$.
Fix $\varepsilon_0>0$.
By part (i), for
$0<\varepsilon\leq\varepsilon_0$,
\[
W^{\varepsilon_0}
\leq W^\varepsilon
\leq\overline W.
\]
Thus, the family
$\{W^\varepsilon:
0<\varepsilon\leq\varepsilon_0\}$
is uniformly bounded.
From the penalized equation,
\[
(g-W^\varepsilon)^+
=
\varepsilon\bigl(T[W^\varepsilon]-b^n\bigr).
\]
Because $T$ is a fixed finite-dimensional
linear operator and $W^\varepsilon$
is uniformly bounded, there exists
$C>0$, independent of $\varepsilon$,
such that
\[
0\leq(g-W^\varepsilon)^+
\leq C\varepsilon.
\]
This proves (ii).

\medskip
\noindent\textbf{(iii) Convergence to the
discrete obstacle problem.}
By part (i), $W^\varepsilon$ increases
componentwise as $\varepsilon\downarrow0$.
The bounds established in part (ii)
show that the componentwise limit
\[
W=\lim_{\varepsilon\downarrow0}
W^\varepsilon
\]
exists and is finite.
The penalty estimate gives
$(g-W^\varepsilon)^+\longrightarrow0$ as  $\varepsilon\downarrow0$. Therefore
$W\geq g$.
Moreover,
\[
T[W^\varepsilon]-b^n
=
\varepsilon^{-1}
(g-W^\varepsilon)^+
\geq0.
\]
This passage to the limit is justified
by the continuity of the discrete
operator $T$. Indeed, for a fixed
spatial grid, $T$ is represented
by the fixed finite-dimensional matrix
$T=\frac{1}{\Delta\tau} \mathrm{Id}
-\frac12 A_h$. Since $W^\varepsilon\to W$
is componentwise on a finite grid,
we also have convergence in the
maximum norm. Consequently,
\[
\begin{aligned}
\|T[W^\varepsilon]-T[W]\|_\infty
&\leq
\|T\|_\infty
\|W^\varepsilon-W\|_\infty
\longrightarrow 0
\qquad(\varepsilon\downarrow0).
\end{aligned}
\]
Hence, $\lim_{\varepsilon\downarrow0} T[W^\varepsilon]=T[W]$.
Passing to the limit yields
\[
T[W]-b^n\geq0.
\]
Now consider a component $i$ for which
$W_i>g_i$. For sufficiently small
$\varepsilon$, one has
$W_i^\varepsilon>g_i$, so that $(g_i-W_i^\varepsilon)^+=0$. The penalized equation then gives
$(T[W^\varepsilon]-b^n)_i=0$. Passing to the limit,
\[
(T[W]-b^n)_i=0.
\]
If $W_i=g_i$, the complementarity
product vanishes automatically.
Consequently,
\[
(T[W]-b^n)\odot(W-g)=0.
\]
Together with the preceding inequalities,
this proves
\[
\min\{T[W]-b^n,\;W-g\}=0.
\]
Finally, we prove the uniqueness of the
discrete obstacle solution.
Suppose that $W$ and $Z$ are two
solutions and that $W\not\leq Z$.
Set
\[
\alpha=
\max_j\frac{W_j-Z_j}{q_j}>0
\]
and choose an index $i$ that
achieves this maximum.
Then $W_i>Z_i\geq g_i$, and
complementarity implies
\[
(T[W]-b^n)_i=0,
\qquad
(T[Z]-b^n)_i\geq0.
\]
Hence
\[
(T[W-Z])_i\leq0.
\]
On the other hand, since $T$ has
nonpositive off-diagonal entries and
$W_j-Z_j\leq\alpha q_j$ for every $j$,
with equality at $i$, we have
\[
(T[W-Z])_i
\geq\alpha(Tq)_i
=\alpha>0,
\]
a contradiction.
Therefore $W\leq Z$.
The interchanging of $W$ and $Z$ gives
$Z\leq W$, and hence $W=Z$.
Thus, the discrete obstacle problem has
a unique solution and the entire
family $W^\varepsilon$ converges
componentwise and monotonically to it.
\end{proof}

\section{Numerical Experiments}\label{sec:experiments}
This section examines price accuracy and coupled mesh-refinement behavior of the proposed HOC-ADI-IMEX-penalty method for American put option pricing under the Bates SVJ model. The formulation and numerical framework are given in Sections~\ref{subsec:transformation}--\ref{sec:penalty_convergence}; see also \cite{Zvan1998,IkonenToivanen2004AML,Ikonen2008,dHalluinForsythLabahn2004NumerMath,inTHoutFoulon2010IJNAM,AndersenAndreasen2000RDR,SalmiToivanen2014ANM,HozmanTichy2022BatesDG,AgazzottiAguilarRinellaKirkby2025SVDEJ}.
We report a smooth-function verification
of the local HOC operator, a comparison
of European Bates prices with independent
Fourier-inversion reference values, and
grid-refinement comparisons for American
Heston and American Bates prices.

\subsection{Verification tests}\label{sec:verif}
We perform three verification tests to assess the main components of the proposed HOC-ADI-IMEX-penalty solver: (i) the local stochastic-volatility discretization, (ii) penalty enforcement of the American obstacle constraint, and (iii) the compensated jump term within the IMEX framework. These tests provide internal consistency checks for the coupled mesh-refinement and pricing-comparison results reported later in Sections~\ref{subsec:53}--\ref{subsec:benchmark_heston}; cf.\ \cite{Zvan1998,IkonenToivanen2004AML,Ikonen2008,dHalluinForsythLabahn2004NumerMath,inTHoutFoulon2010IJNAM,SalmiToivanen2014ANM}.

\begin{figure}[t]
\centering
\includegraphics[width=.75\linewidth]{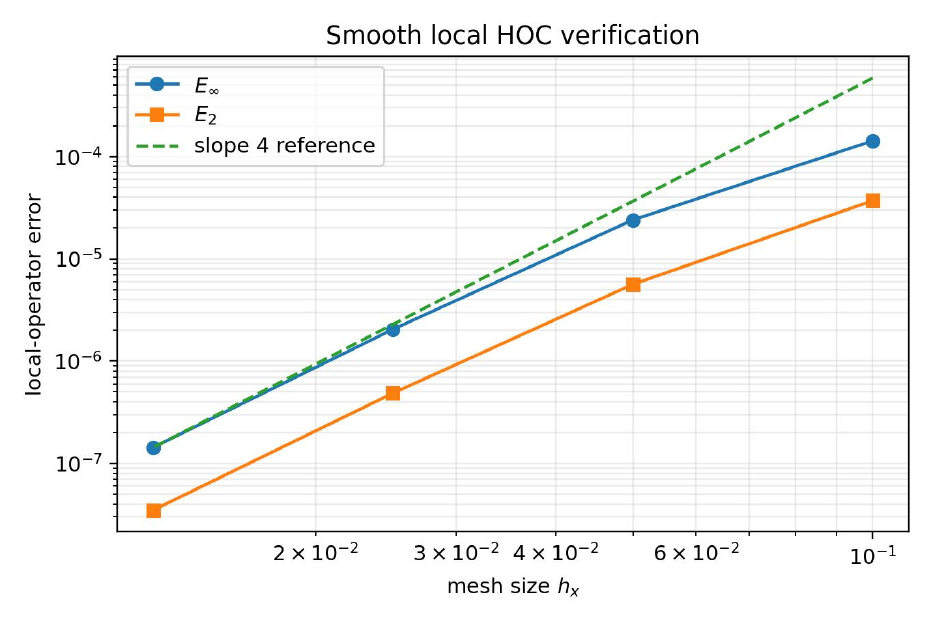}
\caption{
Smooth local-operator HOC verification,
independent of Cases~1--3, using
$u(x,v)=e^{0.3x}\sin[\pi(v-0.1)/0.4]$
on $[-1,1]\times[0.1,0.5]$.
Errors are measured against analytical
derivatives; the dashed line indicates
a reference slope of four.
}
\label{fig:space}
\end{figure}

\textbf{Case 1:} European Bates benchmark,
$\lambda=0.05$, deactivated penalty
$\varepsilon=+\infty$.
\\
With the early-exercise penalty deactivated,
the European Bates problem is used to assess
 numerical discretization against independent
Fourier-inversion reference prices; see
Table~\ref{tab:EuroBates}.
The spatial accuracy of the local HOC operator
is verified separately in Figure~\ref{fig:space}.
For the European benchmark, the left
boundary condition is replaced by
$u(x_{\min},v,\tau)=e^{-r\tau}-e^{x_{\min}}$,
consistent with the European put option asymptotics.

\textbf{Case 2:} American Heston limit, $\lambda=0$, active penalty $\varepsilon>0$.
\\
With $\lambda=0$ and the penalty active, the model reduces to the American Heston problem. This test examines penalty enforcement
without jump effects, consistent with standard penalty and splitting approaches for American options under stochastic volatility \cite{Zvan1998,IkonenToivanen2004AML,Ikonen2008}. For finite $\varepsilon$, small obstacle
violations may remain in the penalized
solution. The corresponding grid-refinement
results are reported in
Table~\ref{tab:heston_case2}.

\textbf{Case 3:} Full Bates SVJ model for American options, $\lambda=0.05$, active penalty.
\\
With both the compensated jump term and the penalty active,
this test evaluates pricing under the full American Bates model; cf.\ \cite{Bates1996,Merton1976JFE,AndersenAndreasen2000RDR,SalmiToivanen2014ANM,HozmanTichy2022BatesDG,AgazzottiAguilarRinellaKirkby2025SVDEJ,dHalluinForsythLabahn2004NumerMath}. 
The corresponding numerical results
are reported in
Table~\ref{tab:american_bates_svj}.

\begin{table}[ht]
\centering
\caption{
Model parameters used in the reported
European Bates, American Heston, and
American Bates pricing experiments.
}
\label{parameters}

\begin{tabular}{lll}
\hline
Parameter & Description & Value \\
\hline

$S$
& Asset price
& $80,\,100,\,120$ \\

$K$
& Strike price
& 100 \\

$T$
& Maturity
& 1 \\

$r$
& Risk-free interest rate
& 0.05 \\

\hline

$\kappa$
& Mean reversion speed
& 2 \\

$\theta$
& Long-run variance
& 0.04 \\

$\sigma$
& Volatility of volatility
& 0.30 \\

$\rho$
& Correlation coefficient
& $-0.5$ \\

$v_0$
& Initial variance
& $0.04$ \\

\hline

$\lambda$
& Jump intensity
& $0,\;0.05$ \\

--
& Jump size distribution $f$
& Normal (Merton) \\

$m$
& Mean of log-jump size
& -0.05 \\

$\delta$
& Std.\ deviation of log-jump size
& 0.10 \\

\hline
\end{tabular}
\end{table}

\begin{table}[ht]
\centering
\caption{
Numerical settings for the European Bates,
American Heston, and American Bates
pricing experiments.
}
\label{tab:num_settings}

\begin{tabular}{lll}
\toprule
Parameter & Description & Value \\
\midrule

$\Omega$
& Computational domain
& $[-5,5]\times[0,1]$ \\

$(N_x,N_v,N_t)$
& Space-time grid sizes
& Experiment-dependent \\

$\Delta\tau$
& Time-step size
& $T/N_t$ \\

$\theta_{\mathrm{ADI}}$
& Douglas splitting parameter
& $1/2$ \\

$\varepsilon$
& Penalty parameter (American cases)
& $\varepsilon=c_\varepsilon\,\Delta\tau$ \\

$c_\varepsilon$
& Penalty constant
& $1$ \\

\bottomrule
\end{tabular}
\end{table}

\subsection{Experimental setup}\label{subsec:exp_setup}

The numerical experiments are based on the transformed American Bates PIDE, truncated domain, and boundary conditions of Section~\ref{subsec:transformation}, together with the HOC spatial discretization, jump approximation, ADI-IMEX time integration, and penalty framework from Sections~\ref{compact discretization} -- \ref{sec:penalty_convergence}. The model parameters used in the reported experiments are listed in Table~\ref{parameters}, and the numerical settings are given in Table~\ref{tab:num_settings}.
The numerical errors are evaluated
according to the reference available
for each experiment.
Figure~\ref{fig:space} presents a
smooth-function verification of the local HOC operator using analytical
derivatives.

For the European Bates model benchmark,
independent Fourier-inversion prices
provide the reference values, whereas
the American Heston and Bates models comparisons
use refined-grid numerical solutions.

\subsection{Coupled space-time mesh refinement}\label{subsec:53}

Let $U_c$ and $U_f$ denote the normalized
solutions ($u=V/K$) on the coarse and
fine grids, respectively, and let $R$
restrict the fine-grid solution to the
coarse-grid nodes. At $\tau=T$, define
\[
D_2=\left(h_xh_v\sum_{i,j}
|(U_c-RU_f)_{i,j}|^2\right)^{1/2}.
\]

\begin{table}
\centering
\caption{
Successive-grid differences for the
American Bates problem, using normalized
solutions and coupled space-time refinement.
}
\label{tab:conv}

\small
\begin{tabular}{lcccc}
\hline
Grid pair~~~~~~~~ $(N_x,N_v,N_t)$
& $D_2$
& $\mathrm{EOC}_2$ \\
\hline
$(50,25,50)~~~\to(100,50,200)$
 & 0.002311  & -- \\
$(100,50,200)\to(200,100,800)$
 & 0.000577 &  2.001 \\
\hline
\end{tabular}
\end{table}

For Table~\ref{tab:conv}, the observed
rate is calculated from the successive-grid
differences in the discrete $L^2$ norm.
Under the coupled refinement
$\Delta\tau\propto h^2$, we compute
\begin{equation}
\mathrm{EOC}_2 =
\log_2\left(
\frac{D_2^{(1)}}{D_2^{(2)}}
\right).
\label{eq:table3EOC}
\end{equation}

Under the coupled refinement in
Table~\ref{tab:conv}, with
$\Delta\tau\propto h^2$ and
$\varepsilon=c_\varepsilon\Delta\tau$,
the successive-grid differences
decrease in the discrete $L^2$ norm,
giving $\mathrm{EOC}_2=2.001$.

The maximum pointwise difference
between the two finest-grid solutions
is approximately $0.003438$,
attained at the variance boundary
$v=0$, near $S=K$.

These quantities measure differences
between numerical solutions rather
than errors against an exact solution.
Therefore, they do not establish
convergence of the complete
numerical scheme.

Theorem~\ref{thm:penalty-convergence}
establishes conditional
$\varepsilon$-convergence only for
an auxiliary one-step problem with
fixed data and discretization
parameters, under an $M$-matrix
assumption that is not generally
guaranteed for the HOC discretization.

A complete stability and convergence
analysis of the fully split Douglas
ADI--IMEX penalty scheme under
simultaneous mesh refinement
remains open.

\subsection{European Bates model benchmark and American grid comparisons}
\label{subsec:benchmark_heston}
To complement the verification tests in Section~\ref{sec:verif},
we report an independent Fourier-inversion
benchmark for the European Bates problem
with deactivated penalty, together with
refined-grid comparisons for the American
Heston limit ($\lambda=0$) and the full
American Bates model ($\lambda=0.05$)
\cite{Bates1996,AndersenAndreasen2000RDR,SalmiToivanen2014ANM,HozmanTichy2022BatesDG,Heston1993,Zvan1998,IkonenToivanen2004AML,Ikonen2008,inTHoutFoulon2010IJNAM,dHalluinForsythLabahn2004NumerMath}.
For identical parameters of the Bates model, 
the early-exercise premium is
$P(S,v,t)=V^{\mathrm{am}}(S,v,t)
-V^{\mathrm{eu}}(S,v,t)\geq0$,
according to the optimal-stopping principle.

For the European Bates model benchmark,
Table~\ref{tab:EuroBates} compares
the prices computed by the proposed
HOC-ADI-IMEX scheme with independent
Fourier-inversion reference prices.
These comparisons assess pricing
accuracy in the European Bates setting,
but do not separately establish the
convergence order of the jump
discretization. 
For Case~2 ($\lambda=0$),
Table~\ref{tab:heston_case2} compares
penalized American Heston prices on
two nested grids; the finer grid serves
as a numerical reference rather than
an independent benchmark.
For the full American Bates SVJ setting, Table~\ref{tab:american_bates_svj} reports American put option prices together with refined-grid reference values and the corresponding errors. The results show reasonable agreement in the in-the-money and at-the-money cases, while the out-of-the-money case is more sensitive to grid resolution, which is consistent with the numerical difficulty of American jump-diffusion problems with explicit nonlocal terms \cite{dHalluinForsythLabahn2004NumerMath,AgazzottiAguilarRinellaKirkby2025SVDEJ}.

For $S=80$ and $K=100$, the reported American put prices in
Tables~\ref{tab:heston_case2} and~\ref{tab:american_bates_svj}
are slightly below the intrinsic value $(K-S)^+=20$.
This indicates that the obstacle constraint
is not enforced exactly at the finite penalty parameter and grid resolutions
used in these computations.

\begin{table}[H]
\centering
\caption{European Bates model put option prices
($K=100$, $v_0=0.04$, $\rho=-0.5$,
$\lambda=0.05$).
The HOC grid is $(200,100,800)$.
Reference prices are obtained by
independent Fourier inversion.}
\label{tab:EuroBates}
\begin{tabular}{cccccc}
\hline
$S$ & $K$ & $V_{\mathrm{ref}}$
& $V_{\mathrm{HOC}}$
& Abs. error & Rel. error \\
\hline
80 & 100 & 16.503344 & 16.552556
& 0.049212 & 0.002982 \\
100 & 100 & 5.547867 & 5.538107
& 0.009760 & 0.001759 \\
120 & 100 & 1.747851 & 1.761085
& 0.013234 & 0.007572 \\
\hline
\end{tabular}
\end{table}
\begin{table}[htbp]
\centering
\caption{Case 2: American Heston model prices
($\lambda=0$, $K=100$, $v_0=0.04$).
The HOC and refined-reference grids
$(N_x,N_v,N_t)$ are $(100,50,200)$
and $(200,100,800)$, respectively.
}
\label{tab:heston_case2}

\begin{tabular}{cccc}
\hline
$S$ & $V_{\mathrm{HOC}}$ & $V_{\mathrm{ref}}$
& Abs. difference \\
\hline
80  & 19.979506 & 19.993949 & 0.014443 \\
100 & 5.998329  & 6.008674  & 0.010345 \\
120 & 1.858208  & 1.829667  & 0.028541 \\
\hline
\end{tabular}

\end{table}

\begin{table}[ht]
\centering
\caption{Case 3: American Bates model put option prices
($K=100$, $v_0=0.04$, $\lambda=0.05$).
For $V_{\mathrm{HOC}}$,
$(N_x,N_v,N_t)=(100,50,200)$ and
$\Delta\tau=0.005$;
for $V_{\mathrm{ref}}$,
$(N_x,N_v,N_t)=(200,100,800)$ and
$\Delta\tau=0.00125$.}
\label{tab:american_bates_svj}

\begin{tabular}{cccccc}
\hline
$S$ & $K$
& $V_{\mathrm{ref}}$
& $V_{\mathrm{HOC}}$
& Abs.\ error
& Rel.\ error \\
\hline
80  & 100 & 19.994067 & 19.980183 & 0.013884 & 0.000694 \\
100 & 100 & 6.067573  & 6.056537  & 0.011036 & 0.001819 \\
120 & 100 & 1.864273  & 1.892789  & 0.028516 & 0.015296 \\
\hline
\end{tabular}
\end{table}

\section{Conclusion}\label{Conclusion}
In this paper, we presented a high-order compact ADI-IMEX penalty method for American put option pricing under the Bates stochastic-volatility jump-diffusion model. After a log-price and backward-time transformation, the problem was formulated as a two-dimensional obstacle PIDE. 
The method combines fourth-order compact
spatial approximations for the directional
local differential operators, a Douglas-type
ADI splitting with
$\theta_{\mathrm{ADI}}=1/2$ and explicit
treatment of the mixed derivative,
Adams-Bashforth extrapolation of the
compensated jump contribution, and a
Moreau-Yosida penalty for the
early-exercise constraint.

At the theoretical level, we established
conditional $\varepsilon$-convergence
for an auxiliary one-step penalized
problem with fixed data and fixed
discretization parameters.

The analysis assumes that $-A_h$,
where $A_h$ is the matrix representation
of the discrete local operator,
is an $M$-matrix, possibly singular.
This property of the $M$-matrix is generally not 
guaranteed for the compact high-order 
spatial discretization employed in the
numerical experiments.
Under this assumption, penalized 
solutions converge to the unique
solution of the corresponding discrete
obstacle problem as
$\varepsilon\downarrow0$.
This theoretical result concerns the
auxiliary fixed-data problem and does
not, by itself, establish convergence
of the complete recursively computed
Douglas ADI-IMEX scheme.
The numerical experiments include smooth-function 
verification of the local HOC operator, an independent
Fourier-inversion benchmark for European Bates prices,
and grid-refinement comparisons for American Heston
and American Bates prices. 

In the full American Bates setting,
comparison with refined-grid reference
values reveals noticeable sensitivity
to spatial resolution, particularly
in the out-of-the-money region.
Consequently, these numerical results
provide evidence of the computational
behavior of the proposed framework
but do not, by themselves, establish
a general convergence order for the
complete Douglas ADI-IMEX
penalty scheme.

Overall, the proposed HOC-ADI-IMEX
penalty method provides a computational
framework for investigating American
option pricing problems under stochastic
volatility and jumps, while further
analysis and numerical validation
remain necessary to establish general
convergence properties of the complete
scheme.
Possible extensions include adaptive refinement near the free boundary, improved high-order treatment of the jump integral on non-aligned grids, and applications to more general L\'evy-driven option pricing models.

\bigskip
\noindent{\bf Declarations}

\smallskip
\noindent{\bf Conflict of~interest} \quad The authors declare that they have no conflict of~interest

\smallskip
\noindent{\bf Author Contributions} \quad The authors contributed equally to the development of this manuscript.

\setlength{\bibitemsep}{3pt}

\bibliographystyle{apacite}
\bibliography{paper}

\end{document}